\documentclass[preprint,11pt,number,sort&compress]{elsarticle}

\usepackage[margin=0.9in]{geometry}
\usepackage{amsmath,amssymb,amsfonts}
\usepackage{graphicx}
\usepackage{booktabs}
\usepackage{array}
\usepackage{url}
\usepackage{xcolor}
\usepackage{float}
\usepackage{lineno}
\definecolor{linkblue}{RGB}{0,68,136}
\usepackage[colorlinks=true,linkcolor=linkblue,citecolor=linkblue,urlcolor=linkblue,bookmarks=true,bookmarksopen=true]{hyperref}

\graphicspath{{figures/}}
\journal{Journal of Electrocardiology}

\begin{document}
%\modulolinenumbers[5]
%\linenumbers

\begin{frontmatter}

\title{Signal Distortion, ST-Segment Bias, and Waveform Adaptation in Simultaneous Wearable Smartwatch and 12-Lead Electrocardiograms}

\author[inst1]{Sagnik De\corref{cor1}}
\ead{sagnikde2003@gmail.com}
\author[inst2]{Anil Kumar Gupta}
\cortext[cor1]{Corresponding author.}
\address[inst1]{Institute of Radio Physics \& Electronics, University of Calcutta, Kolkata 700009, India}
\address[inst2]{HPC I\&E Group, Centre for Development of Advanced Computing, Pune 411008, India}

\begin{abstract}
\noindent\textit{Background.} Consumer wearable smartwatches record single-lead (Lead~I) electrocardiograms (ECGs), whereas reference algorithms rely on diagnostic 12-lead recorders. This study quantifies signal agreement, filtering effects, beat timing, ST-segment bias, and waveform adaptation using simultaneous wearable and clinical recordings.

\noindent\textit{Methods.} This study analyzed 647 thirty-second Garmin Venu~3 wearable Lead~I tracings (128~Hz) paired simultaneously with Mason--Likar 12-lead ECGs (500~Hz) from 32 healthy adults at rest before and after exercise (601 reliably aligned pairs; no clinician-adjudicated diagnoses). Cross-spectral identification characterized the effective passband. Morphology, ST bias, and 30~s heart-rate variability (HRV) were evaluated with Pan--Tompkins and Hilbert-envelope detectors. Subject-grouped 8-fold cross-validation compared robust Wiener filters with a 6,481-parameter 1D residual CNN (ResCNN).

\noindent\textit{Results.} Median clinical Lead~I energy above 64~Hz was 0.0007\% (mean 0.001\%). The wearable showed linear midband gain (5--22~Hz, median $+0.96$~dB, coherence 0.887), a steep low-pass cutoff near 24--25~Hz ($-20.6$~dB at 30~Hz), and sub-2~Hz drift ($\gamma^2\le 0.10$). Negative ST bias occurred in 98.7\% of windows (median $-40.1~\mu$V); filtering clinical Lead~I to 1.5--25~Hz cut this bias by 74\% ($-10.1~\mu$V). Both detectors confirmed an HRV threshold (RMSSD MAE 0.70--0.71~ms at $F_1=1.0$ vs.\ 66.0--81.3~ms at $F_1<1.0$). All three wearable atrial fibrillation labels came from one 19-year-old with high cyclical RR variability. The three-initialization ResCNN ensemble achieved median $r=0.944$, SNR $+9.13$~dB, LSD $2.68$~dB, ST bias $-1.1~\mu$V, and full-beat correlation 0.986.

\noindent\textit{Conclusions.} Wearable smartwatch Lead~I distortion reflects an effective 1.2--25~Hz passband and drift rather than 128~Hz sampling. Accounting for filter-induced ST bias, beat-artifact filtering, and lightweight adaptation improves wearable-to-clinical agreement.
\end{abstract}


\end{frontmatter}

\section{Introduction}
Consumer wearable smartwatches equipped with dry metallic electrodes enable opportunistic single-lead (Lead~I) electrocardiogram (ECG) recording outside hospital settings. Early clinical studies established automated atrial fibrillation (AF) detection using single-lead smartwatch algorithms~\cite{bumgarner2018smartwatch}, followed by large-scale population screening~\cite{perez2019large}, multichannel positioning for ST-segment evaluation~\cite{spaccarotella2020multichannel}, and practical clinical guidance from the European Heart Rhythm Association~\cite{svennberg2022digital}. Subsequent evaluations demonstrated that diagnostic accuracy varies across rhythm conditions beyond simple sinus-versus-AF classification~\cite{strik2021smartwatch}, differs among competing smartwatch hardware models~\cite{abualrub2022smartwatch}, degrades with coexisting ECG anomalies~\cite{racine2022coexisting}, and produces non-trivial inconclusive rates in head-to-head validation~\cite{mannhart2023basel}. Applications have also expanded to pediatric ECG acquisition~\cite{leroux2022pediatric}, detection of non-AF abnormalities outside standard wrist placement~\cite{ploux2022beyond}, validation of precordial lead reconstructions~\cite{vanderzande2023precordial}, and broader clinical use beyond arrhythmia screening~\cite{strik2024beyond}. Automated interpretation models intended for wearable devices, however, are commonly trained on Lead~I cropped from large 12-lead archives such as PTB-XL~\cite{wagner2020ptbxl}, short single-lead challenge data~\cite{clifford2017af}, ambulatory patch recordings~\cite{hannun2019cardiologist}, or multi-lead deep-learning cohorts~\cite{ribeiro2020automatic}, implicitly assuming that resampling reproduces the wearable waveform. Recent investigations caution that models trained on clinical Lead~I lose accuracy when transferred directly to smartwatch Lead~I~\cite{jang2025mismatch}, emphasizing the translational gap between hospital and wearable electrocardiography~\cite{elmedany2026wrist}.

In electrocardiological practice, a wrist-to-contralateral-finger dry-electrode tracing differs substantially from a diagnostic 12-lead recording~\cite{kligfield2007recommendations}. Differences arise from electrode geometry (torso-based Mason--Likar placement~\cite{mason1966new} versus peripheral dry contact), proprietary analog and digital front-end passbands, contact impedance, and low-frequency motion drift~\cite{li2008robust}. Deviations in low-frequency cutoff and phase response have long been recognized as technical error sources: inadequate low-frequency amplifier response alters waveform baselines~\cite{berson1966low}, nonlinear phase response distorts ECG waves~\cite{tayler1983signal}, design-related high-pass behavior produces artefactual ST-segment shifts~\cite{tayler1985artefactual}, and elevated 0.5~Hz monitoring cutoffs distort ST-segment interpretation compared with 0.05~Hz diagnostic filtering~\cite{buendia2012highbandpass}. Accordingly, guidelines from the American Heart Association, American College of Cardiology Foundation, and Heart Rhythm Society specify low-frequency corners well below 1~Hz to preserve true ST-segment level and T-wave morphology~\cite{kligfield2007recommendations}. Without simultaneous dual-device ground truth, it is difficult to separate genuine electrophysiologic variation from device filtering artifacts, rhythm-classifier alerts, or detector errors.

The recently released open-access dataset of Puszkarski \emph{et al.}~\cite{puszkarski2026smartwatch}, hosted on PhysioNet~\cite{goldberger2000physionet}, provides continuous 500~Hz clinical 12-lead ECGs recorded simultaneously with 30~s wrist-worn Garmin Venu~3 wearable Lead~I tracings (128~Hz) from 32 healthy adults at rest before and after cycle-ergometer exercise. To bridge wearable sensing and clinical electrocardiology quantitatively, this paper makes four principal contributions. First, cross-spectral system identification characterizes the effective frequency response, phase behavior, and coherence of the consumer wearable relative to simultaneous clinical Lead~I, separating hardware filtering from incoherent drift and quantifying energy above the 64~Hz Nyquist limit. Second, systematic passband ablation demonstrates that an elevated high-pass cutoff explains most of the systematic negative ST-segment bias observed in the wearable tracings. Third, beat timing, P-QRS-T morphology, ultra-short 30~s heart-rate variability (HRV) under two independent QRS detectors, and unmodified wearable-application output labels are evaluated rigorously without inferring unverified clinical diagnoses. Fourth, a strict leave-four-subjects-out benchmark compares robust linear Wiener filters with a compact 6,481-parameter 1D residual convolutional network, auditing downstream ST-segment bias, template fidelity, HRV error, and cross-lead coupling across Leads~II to V6.

The remainder of this paper is organized as follows. Section~2 describes the simultaneous wearable and clinical dataset, temporal alignment, spectral and morphological methodology, and subject-grouped waveform adaptation framework. Section~3 presents the results for alignment and application outputs, effective passband and ST-segment bias, Lead~I polarity and HRV agreement, waveform adaptation and clinical fidelity, and cross-lead coupling. Section~4 discusses practical implications for wearable electrocardiology along with study limitations, and Section~5 concludes the paper.

\section{Methods}

\subsection{Study Population and Simultaneous Recording Protocol}
This secondary analysis examined the publicly available PhysioNet dataset of simultaneous smartwatch and 12-lead ECGs (version 1.0.0, CC~BY~4.0)~\cite{puszkarski2026smartwatch}. The cohort comprised 32 healthy adult volunteers (21 men, 11 women; age $24.6\pm3.2$~years, range 19--30~years; height $177.1\pm10.7$~cm; body mass $72.4\pm12.2$~kg; body mass index $22.9\pm2.4$~kg/m$^2$; self-reported exercise training $167\pm134$~min/week). Five participants (15.6\%) were aged 19--21~years, below the typical 22-year minimum intended-use age labeled for commercial smartwatch ECG applications.

\begin{figure}[!htbp]
\centering
\includegraphics[width=0.96\textwidth,height=0.33\textheight,keepaspectratio]{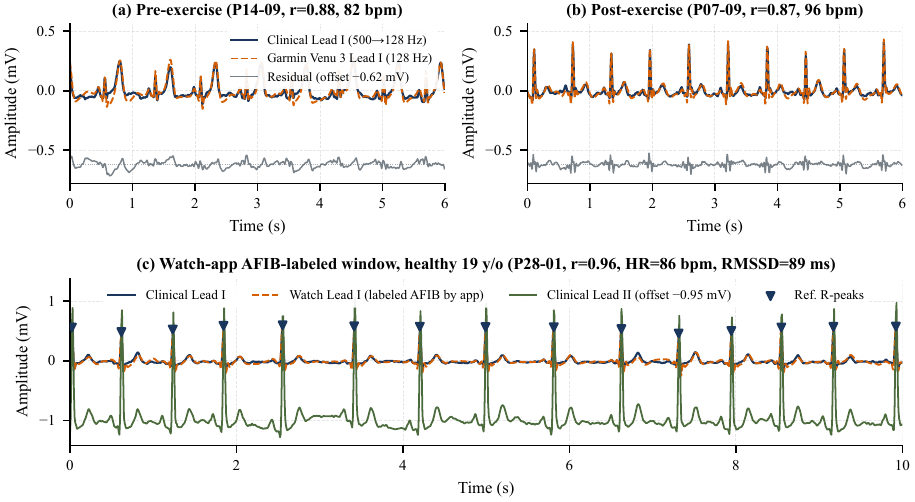}
\caption{Simultaneous clinical Lead~I (500 to 128~Hz, navy solid) and Garmin Venu~3 Lead~I (128~Hz, orange dashed) after 0.5--40~Hz zero-phase bandpass filtering. (a)~Representative pre-exercise recording from Subject P14 ($r=0.88$, 82~bpm) with residual trace offset by $-0.62$~mV. (b)~Representative post-exercise recording from Subject P07 ($r=0.87$, 96~bpm). (c)~Pre-exercise recording from 19-year-old Subject P28 carrying an unmodified, non-clinical atrial fibrillation label from the watch application ($r=0.96$, HR 86~bpm, RMSSD 89~ms), displayed with simultaneous clinical Lead~II (offset $-0.95$~mV) and reference R-peaks, showing irregular RR intervals with preserved beat morphology.}
\label{fig:waveforms}
\end{figure}

All recordings were obtained with participants seated at rest before and after a submaximal cycle-ergometer exercise phase performed at 40\% of predicted maximum workload; the active cycling phase itself is excluded from the released corpus. Continuous clinical 12-lead ECGs (I, II, III, aVR, aVL, aVF, and V1--V6) were acquired using Mason--Likar torso electrode placement~\cite{mason1966new} at 500~Hz with 16-bit resolution (64 recordings lasting 504--598~s each). Simultaneously, a Garmin Venu~3 smartwatch acquired 647 single-lead (Lead~I) 30~s windows at 128~Hz (322 pre-exercise, 325 post-exercise; 3,840 samples per window). Of these, 639 windows (98.8\%) constituted the balanced quality-blind subset comprising the first ten recordings per participant per condition, and eight additional windows were acquired at operator discretion. Unmodified rhythm classifications and mean heart rates exported by the wearable application accompanied each segment; as specified in the original dataset description, these outputs were generated using a single fixed account profile rather than individual participant profiles. Representative simultaneous wearable and clinical recordings illustrating pre-exercise rest, post-exercise rest, and a flagged wearable segment are shown in Fig.~\ref{fig:waveforms}.

\subsection{Temporal Alignment and Signal Conditioning}
Because the 12-lead recorder and smartwatch ran on independent internal clocks, each 30~s watch window was aligned to its overlapping clinical recording using the dataset's beat-refined cross-correlation offsets. Quantitative waveform analyses included only windows satisfying temporal verification, defined as R-peak-refined lag within 4~ms of unrefined cross-correlation and latency within 10~s of the recording's median clock offset, yielding 601 reliably aligned windows (311 pre-exercise, 290 post-exercise) and 46 excluded alignment failures.

To retain millisecond precision without snapping to the nearest 2~ms clinical sample, all 12 clinical channels were linearly interpolated onto a shifted 500~Hz grid starting at the exact sub-sample offset, padded symmetrically with 125 reflected boundary samples to suppress edge transients, and resampled to 128~Hz via the exact rational factor $32/125$ using zero-phase polyphase anti-aliasing filtering. Signals were converted to millivolts using header calibration gains and DC-centered. Unless specified as raw, primary comparisons applied a 4th-order zero-phase Butterworth bandpass filter (0.5--40~Hz) to both devices, corresponding to standard monitoring bandwidth~\cite{kligfield2007recommendations}.

\subsection{Cross-Spectral Characterization and Passband Ablation}
Power spectral densities $P_{xx}(f)$ (clinical Lead~I), $P_{yy}(f)$ (watch Lead~I), and cross-spectral density $P_{xy}(f)$ were computed per window on mean-removed 128~Hz signals using Welch's method~\cite{welch1967use} (Hann window, 512 samples, 50\% overlap, 0.25~Hz frequency resolution). Spectra of the original 500~Hz clinical Lead~I used 2,048-sample segments to measure energy above the 64~Hz smartwatch Nyquist limit. Ensemble averages across all 601 aligned windows produced the empirical transfer function $H(f) = \bar{P}_{xy}(f)/\bar{P}_{xx}(f)$, magnitude-squared coherence $\gamma^2(f) = |\bar{P}_{xy}(f)|^2/(\bar{P}_{xx}(f)\bar{P}_{yy}(f))$, and amplitude ratio $\sqrt{\bar{P}_{yy}(f)/\bar{P}_{xx}(f)}$. Comparing $|H(f)|$ with $\sqrt{\bar{P}_{yy}/\bar{P}_{xx}}$ distinguishes linear signal attenuation (both decline together) from uncorrelated additive drift or noise ($|H(f)|$ falls while the amplitude ratio stays elevated).

Descriptive signal quality indices (kurtosis, skewness, 5--15 vs.\ 5--40~Hz QRS spectral ratio, and baseline stability) were calculated alongside standard rhythm metrics~\cite{li2008robust}. To test directly whether high-pass filtering explains ST-segment deviation on the smartwatch trace, clinical Lead~I was filtered across seven candidate bands spanning 0.5--40~Hz to 1.5--25~Hz while holding the watch trace fixed at 0.5--40~Hz, evaluating Pearson correlation, normalized root-mean-square error (NRMSE), waveform SNR, and per-beat median ST-segment bias (using magnitude-peak localization on the filtered clinical trace; this differs by less than 1~$\mu$V from the median-template ST bias defined below).

\subsection{QRS Detection, Ultra-Short HRV, and P-QRS-T Morphology}
Primary QRS detection employed a Pan--Tompkins-inspired algorithm~\cite{pan1985realtime} using a 5--15~Hz bandpass filter, differentiation, squaring, 150~ms moving-window integration, adaptive percentile thresholding, and a 280~ms refractory period, refined to the local extremum of a 0.5~Hz high-pass-filtered signal. Because 10 of 32 healthy participants showed a predominantly negative Lead~I deflection at the QRS peak relative to the PR baseline, dominant polarity was estimated per recording prior to refinement. To verify that beat-timing and HRV findings did not depend on a single detector, all 601 aligned pairs were independently re-analyzed using a second QRS detector combining an 8--20~Hz bandpass filter, a 60~ms smoothed Hilbert-transform analytic envelope~\cite{benitez2001hilbert}, and median-absolute-deviation thresholding.

Reference and smartwatch R-peaks were matched one-to-one within $\pm50$~ms to calculate sensitivity, positive predictive value, $F_1$, and mean absolute timing error (MAE). Mean heart rate, mean RR interval, SDNN, and RMSSD were computed from physiologically plausible intervals (300--2,000~ms)~\cite{taskforce1996hrv}. Prior work examined 30~s RMSSD for mobile monitoring~\cite{salahuddin2007ultra} and large-cohort validity~\cite{munoz2015validity}, while a critical review emphasized the methodological caution required for ultra-short HRV norms~\cite{shaffer2020critical}; accordingly, HRV metrics are used here strictly to quantify paired device agreement rather than clinical autonomic tone. Per-window median beat templates spanning $[-250,+440]$~ms relative to reference R-peaks were baseline-adjusted over the PR segment ($[-120,-60]$~ms; minimum five beats required). Sub-window Pearson correlations were computed for the P wave ($[-220,-80]$~ms), QRS complex ($[-50,+60]$~ms), and T wave ($[+140,+380]$~ms), along with R-wave amplitude ratio and ST-segment bias measured over $[+60,+100]$~ms after the R-peak (watch minus clinical, in $\mu$V). Subject-level differences between pre- and post-exercise means ($N=32$) were tested using two-sided Wilcoxon signed-rank tests. Sensitivity analyses repeated correlation and ST-bias summaries on the 593 aligned balanced-subset windows and on the 499 windows classified as normal sinus rhythm by the watch.

\subsection{Subject-Grouped Waveform Adaptation and Cross-Lead Analysis}
To evaluate how much smartwatch-to-clinical discrepancy can be corrected without subject leakage, translation models were trained and tested using 8-fold leave-four-subjects-out cross-validation across all 601 aligned windows, mapping 0.5--40~Hz watch Lead~I ($x$) to clinical Lead~I ($y$). Alongside the unmodified watch baseline, scalar gain calibration was estimated in the reverse direction ($y\approx gx$, $g=\sum xy/\sum x^2$) both unweighted and with unsupervised, input-only inverse-variance weights $w_i=\min(1,\mathrm{med}(\sigma_x^2)/\sigma_{x,i}^2)$ derived strictly within each training fold. (Note that this differs from the descriptive forward gain $\alpha$ reported in Section~3.3, which regresses watch onto clinical Lead~I, $x\approx \alpha y$, and is therefore unaffected by watch-side transient variance.) Weighting prevented two isolated high-amplitude watch bursts (standard deviation 1.04--1.05~mV, versus clinical maximum 0.194~mV) from inducing severe regression dilution in L2 normal equations.

Two weighted linear Wiener baselines were fitted under identical folds. The time-domain estimator was a symmetric non-causal 65-tap FIR filter ($\pm250$~ms at 128~Hz) solved via ridge-regularized Toeplitz equations ($\lambda=10^{-2}$ scaled by mean diagonal energy). The frequency-domain estimator applied $H_W(f)=\bar{S}_{xy}(f)/(\bar{S}_{xx}(f)+\lambda\langle\bar{S}_{xx}\rangle)$ with $\lambda=5\times10^{-3}$ via FFT filtering.

The nonlinear model was a compact 6,481-parameter 1D residual convolutional network (ResCNN) comprising a 16-channel stem (kernel size 7), three dilated residual blocks (kernel size 7, dilations 1, 2, and 4, GELU activations, and $1\times1$ projections), and a zero-initialized residual head so training begins from the identity mapping. Each fold trained for 22 epochs using AdamW (learning rate $5\times10^{-3}$, weight decay $10^{-4}$, cosine decay, batch size 32, random 4~s crops of 512 samples) under a robust hybrid loss ($0.5\,\mathrm{MSE}+0.5\,\mathrm{MAE}$). Stability was evaluated across three independent per-fold random initializations, and single-window CPU inference latency was averaged over 100 forward passes.

Outputs were scored per window by Pearson $r$, NRMSE ($\mathrm{RMSE}/\sigma_y$), SNR ($10\log_{10}(\|y\|^2/\|p-y\|^2)$), and log-spectral distance (LSD, RMS dB error across 0.5--40~Hz). Beat-derived agreement was assessed via Bland--Altman analysis~\cite{bland1986statistical}. Downstream electrocardiological fidelity, including ST-segment bias, P-QRS-T template correlations, R-wave amplitude ratio, R-peak $F_1$, and RMSSD error, was audited across all 601 held-out predictions on 0.5--40~Hz bandpassed traces. Finally, single-slope linear projection across identical folds quantified how smartwatch distortion propagates when estimating Leads~II--V6 from Lead~I.

\section{Results}

\subsection{Temporal Alignment and Unmodified Wearable-Application Outputs}
\begin{figure}[!htbp]
\centering
\includegraphics[width=0.96\textwidth,height=0.30\textheight,keepaspectratio]{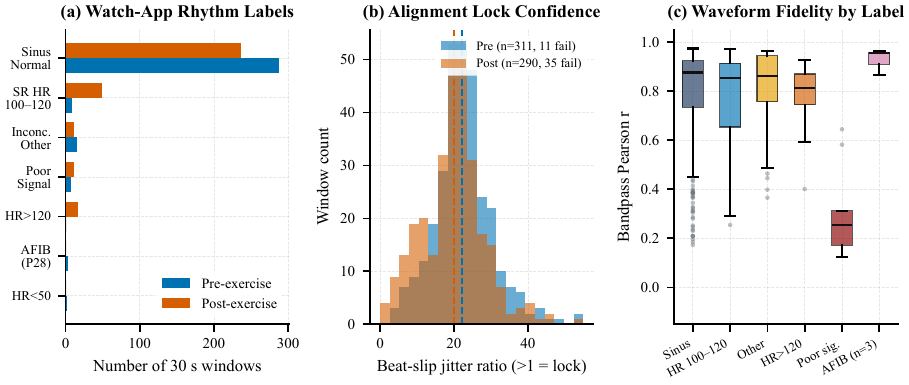}
\caption{Quality and alignment audit. (a)~Unmodified Garmin Venu~3 rhythm classifications across all 647 recordings. (b)~Beat-slip jitter ratio among the 601 aligned windows (dashed lines denote medians, 22.25 pre-exercise and 20.07 post-exercise); post-exercise incurred 35 alignment failures versus 11 pre-exercise. (c)~Bandpass Pearson $r$ stratified by watch classification on aligned windows, separating genuine low-SNR corruption from clean high-HRV sinus traces.}
\label{fig:quality}
\end{figure}

Of 647 total smartwatch recordings, 601 (92.9\%) achieved reliable beat-refined alignment, while 46 failed (30 lacked consistent cross-correlation agreement, 13 fell back to median clock latency, and 3 used unrefined cross-correlation). Alignment failure occurred more than three times as often post-exercise (35/325, 10.8\%) as pre-exercise (11/322, 3.4\%). Among aligned windows, no polarity inversions were observed, and the median beat-slip jitter ratio remained high (22.25 pre-exercise, 20.07 post-exercise; Fig.~\ref{fig:quality}(b)).

\begin{table}[!htbp]
\centering
\caption{Alignment Outcomes and Unmodified Non-Clinical Watch-Application Labels Across All 647 Recordings}
\label{tab:audit}
\footnotesize
\setlength{\tabcolsep}{5pt}
\resizebox{\ifdim\width>\textwidth\textwidth\else\width\fi}{!}{%
\begin{tabular}{lrrrrrr}
\toprule
Watch Label & Pre & Post & Total & Aligned & Fail & Med.\ $r$ \\
\midrule
Normal sinus & 287 & 236 & 523 & 499 & 24 & 0.875 \\
Sinus HR 100--120 & 8 & 49 & 57 & 49 & 8 & 0.854 \\
Inconclusive other & 16 & 11 & 27 & 26 & 1 & 0.862 \\
Poor signal & 7 & 12 & 19 & 9 & 10 & 0.253 \\
HR above 120 & 0 & 17 & 17 & 14 & 3 & 0.811 \\
Atrial fibrillation & 3 & 0 & 3 & 3 & 0 & 0.954 \\
HR below 50 & 1 & 0 & 1 & 1 & 0 & 0.280 \\
\midrule
Total & 322 & 325 & 647 & 601 & 46 & 0.868 \\
\bottomrule
\end{tabular}%
}
\end{table}

Table~\ref{tab:audit} summarizes unmodified watch-application output labels (not clinician-adjudicated diagnoses). The normal-sinus label was assigned to 523 of 647 recordings (80.8\%), decreasing from 89.1\% pre-exercise to 72.6\% post-exercise. This drop largely reflected higher post-exercise resting heart rate (non-zero application HR mean $74.8\pm11.6$ to $87.7\pm18.6$~bpm), placing 66 post-exercise windows into the application's elevated-rate inconclusive categories (100--120 and above 120~bpm) despite strong waveform agreement (median $r=0.811$--$0.854$). All 19 poor-signal outputs corresponded to exported application heart rate equal to zero.

\begin{figure}[!htbp]
\centering
\includegraphics[width=0.96\textwidth,height=0.30\textheight,keepaspectratio]{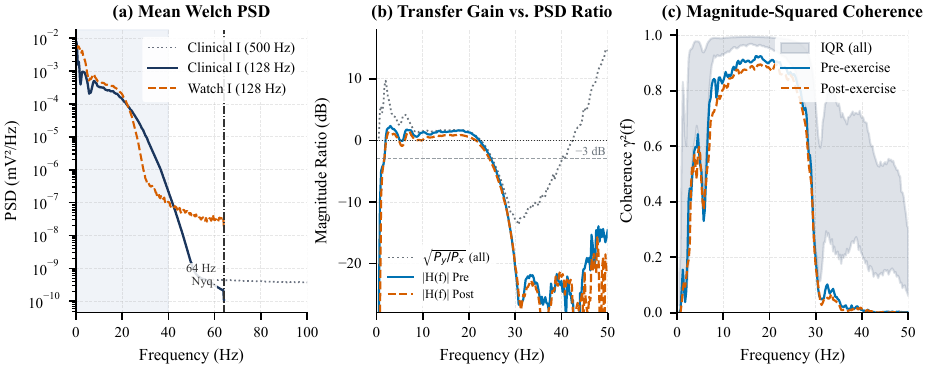}
\caption{Cross-spectral identification across 601 aligned windows. (a)~Mean Welch PSD of clinical 500~Hz Lead~I (dotted), resampled 128~Hz clinical Lead~I (navy), and Garmin Venu~3 Lead~I (orange dashed); shading indicates 0.5--40~Hz. Only 0.001\% of clinical Lead~I energy lies above 64~Hz. (b)~Empirical transfer gain $|H(f)|$ (pre-exercise blue, post-exercise orange dashed) versus amplitude ratio $\sqrt{P_y/P_x}$ (gray dotted), separating incoherent low-frequency drift ($<2$~Hz) from steep low-pass attenuation (24--35~Hz). (c)~Magnitude-squared coherence $\gamma^2(f)$ with population interquartile range.}
\label{fig:spectral}
\end{figure}

\subsection{Effective Passband and High-Pass Origin of ST-Segment Bias}
Cross-spectral analysis (Fig.~\ref{fig:spectral}) identified three frequency regimes. Below 2~Hz, transfer gain $|H(f)|$ fell sharply ($-42.5$~dB at 0.5~Hz, $-21.4$~dB at 0.75~Hz, $-6.7$~dB at 1.0~Hz, and $-0.2$~dB at 2.0~Hz) with coherence $\gamma^2\le 0.10$, while $\sqrt{P_y/P_x}$ stayed positive ($+0.34$ to $+9.70$~dB), indicating that sub-2~Hz watch energy is dominated by uncorrelated baseline drift. Mean power below 0.5~Hz was lower on the watch (3.75\%) than on raw clinical Lead~I (9.70\%), so 0.5--40~Hz bandpassing increased median correlation from 0.799 (raw) to 0.868.

Between 5 and 22~Hz, the watch behaved as a near-zero-phase linear channel with median $|H(f)|=+0.96$~dB (range $-0.55$ to $+1.59$~dB), phase magnitude within $7.3^\circ$ across 5--22~Hz (within $8.8^\circ$, mean $4.7^\circ$ across 2--25~Hz), and median coherence 0.887 (0.76 to 0.91 across 8--22~Hz, peaking at 0.908 at 18.0~Hz). Between 24 and 35~Hz, $|H(f)|$ and $\sqrt{P_y/P_x}$ declined together ($-2.2/-1.5$~dB at 24~Hz, $-3.6/-2.9$~dB at 25~Hz, $-10.7/-9.1$~dB at 28~Hz, and $-20.6/-13.0$~dB at 30~Hz), delineating a steep low-pass cutoff near 24--25~Hz. Above 40~Hz, coherence fell below 0.012 while $\sqrt{P_y/P_x}$ rose to $+14.5$--$+19.8$~dB (50--60~Hz) because the flat watch noise floor exceeded the steeper clinical roll-off. Median energy above 64~Hz in 500~Hz clinical Lead~I was 0.0007\% (mean 0.001\%), ruling out 128~Hz sampling as a meaningful constraint.

\begin{table}[!htbp]
\centering
\caption{Clinical Lead~I Passband-Matching Ablation Across 601 Aligned Windows (Watch Fixed at 0.5--40~Hz)}
\label{tab:passband}
\footnotesize
\setlength{\tabcolsep}{5pt}
\resizebox{\ifdim\width>\textwidth\textwidth\else\width\fi}{!}{%
\begin{tabular}{lccccc}
\toprule
Clinical Band & Med.\ $r$ & NRMSE & SNR (dB) & $\lvert\mathrm{ST\ diff.}\rvert$ ($\mu$V) & ST Bias ($\mu$V) \\
\midrule
0.5--40~Hz & 0.868 & 0.573 & +4.84 & 40.5 & $-39.5$ \\
0.67--25~Hz & 0.881 & 0.568 & +4.92 & 39.6 & $-38.7$ \\
0.8--30~Hz & 0.884 & 0.552 & +5.17 & 38.3 & $-37.8$ \\
1.0--25~Hz & 0.895 & 0.557 & +5.08 & 33.7 & $-33.4$ \\
1.0--28~Hz & 0.896 & 0.548 & +5.22 & 33.5 & $-33.0$ \\
1.2--25~Hz & 0.899 & 0.578 & +4.76 & 25.2 & $-24.6$ \\
1.5--25~Hz & 0.890 & 0.621 & +4.14 & 13.2 & $-10.1$ \\
\bottomrule
\end{tabular}%
}
\end{table}

Refiltering clinical Lead~I (Table~\ref{tab:passband}) provided direct causal evidence for the filter hypothesis. Narrowing clinical Lead~I to 1.2--25~Hz raised median correlation to 0.899 (with SNR peaking at $+5.22$~dB at 1.0--28~Hz), and increasing the high-pass cutoff from 0.5 to 1.5~Hz reduced median ST-segment bias by 74\% (from $-39.5$ to $-10.1~\mu$V; median absolute difference from 40.5 to $13.2~\mu$V). Thus, the negative ST bias observed in 593 of 601 watch windows (98.7\%, median $-40.1~\mu$V) is predominantly a high-pass filter undershoot artifact rather than an electrode-axis effect. Sensitivity analyses yielded virtually identical estimates on the 593 balanced-subset windows ($r=0.867$, ST bias $-40.2~\mu$V) and 499 normal-sinus windows ($r=0.875$, ST bias $-42.3~\mu$V).

\subsection{Lead~I Polarity, Post-Exercise Morphology, and HRV Beat-Error Threshold}
Across 601 aligned windows (Table~\ref{tab:prepost}), median beat template correlation reached 0.966 (QRS 0.984, T wave 0.969, P wave 0.900), and median watch R-wave amplitude exceeded clinical Lead~I by 7.6\% (median ratio 1.076, consistent with the $+0.96$~dB median midband gain). Notably, 10 of 32 healthy adults (31.3\%) displayed a predominantly negative median Lead~I deflection at the detected QRS peak relative to the PR baseline under Mason--Likar torso placement. Post-exercise recovery produced modest but statistically consistent declines in per-subject mean raw correlation ($p=1.1\times10^{-4}$), bandpass correlation ($p=8.3\times10^{-3}$), effective gain ($p=5.2\times10^{-6}$), scaled SNR ($p=0.029$), P-wave correlation ($p=6.6\times10^{-4}$), and T-wave correlation ($p=6.7\times10^{-5}$), whereas QRS correlation remained unchanged ($p=0.548$).

\begin{table}[!htbp]
\centering
\caption{Signal, Morphology, and Beat-Timing Fidelity Across Rest Conditions (Window-Level Medians; Subject-Level Wilcoxon $p$-Values, $N=32$)}
\label{tab:prepost}
\footnotesize
\setlength{\tabcolsep}{5pt}
\resizebox{\ifdim\width>\textwidth\textwidth\else\width\fi}{!}{%
\begin{tabular}{lcccc}
\toprule
Metric (Median) & All ($n=601$) & Pre ($n=311$) & Post ($n=290$) & $p$-value (subj.) \\
\midrule
Heart rate, ref.\ (bpm) & 78.4 & 76.0 & 86.6 & $1.4\times10^{-9}$ \\
Pearson $r$ (raw) & 0.799 & 0.829 & 0.740 & $1.1\times10^{-4}$ \\
Pearson $r$ (0.5--40~Hz) & 0.868 & 0.878 & 0.857 & $8.3\times10^{-3}$ \\
OLS gain $\alpha$ (ref to watch) & 1.023 & 1.057 & 0.975 & $5.2\times10^{-6}$ \\
Scaled SNR (dB) & +4.84 & +5.28 & +4.41 & 0.029 \\
Direct SNR (dB) & +4.84 & +4.97 & +4.62 & 0.421 \\
R-peak $F_1$ ($\pm50$~ms) & 1.000 & 1.000 & 1.000 & 0.369 \\
R-peak MAE (ms) & 0.92 & 0.93 & 0.89 & 0.139 \\
Template $r$ (full beat) & 0.966 & 0.965 & 0.967 & 0.062 \\
Template P-wave $r$ & 0.900 & 0.909 & 0.887 & $6.6\times10^{-4}$ \\
Template QRS $r$ & 0.984 & 0.984 & 0.985 & 0.548 \\
Template T-wave $r$ & 0.969 & 0.972 & 0.965 & $6.7\times10^{-5}$ \\
R-amp.\ ratio (watch/ref) & 1.076 & 1.093 & 1.045 & n.a. \\
ST bias, watch$-$ref ($\mu$V) & $-40.1$ & $-43.7$ & $-37.1$ & n.a. \\
\bottomrule
\end{tabular}%
}
\end{table}

\begin{figure}[!htbp]
\centering
\includegraphics[width=0.96\textwidth,height=0.30\textheight,keepaspectratio]{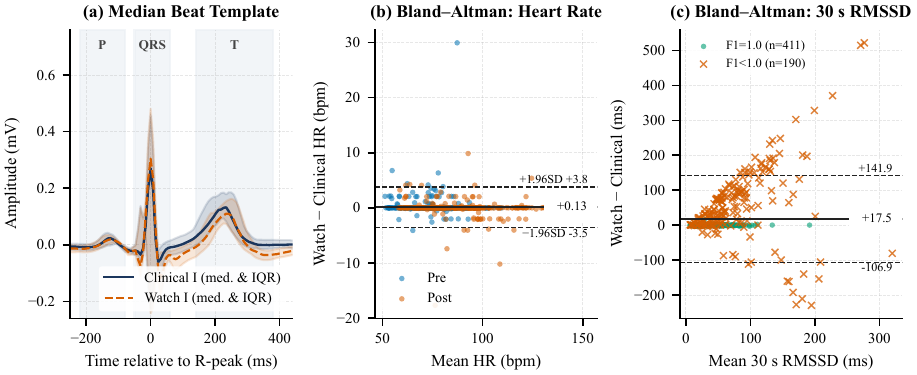}
\caption{Beat morphology and Bland--Altman agreement across 601 aligned windows. (a)~Population median beat template and interquartile range aligned on reference R-peaks, shading P ($[-220,-80]$~ms), QRS ($[-50,+60]$~ms), and T ($[+140,+380]$~ms) intervals and illustrating post-QRS negative undershoot on the watch trace. (b)~Heart rate agreement (bias $+0.13$~bpm, 95\% LoA $[-3.53,+3.79]$~bpm). (c)~30~s RMSSD agreement stratified by exact beat detection; windows with $F_1=1.0$ ($n=411$, green) cluster tightly around zero error (MAE 0.71~ms), whereas imperfect detections ($n=190$, orange crosses) drive nearly all large discrepancies (MAE 81.3~ms).}
\label{fig:morph}
\end{figure}

Under Pan--Tompkins detection, mean heart rate agreed closely between devices (bias $+0.13$~bpm, SD 1.87~bpm, 95\% LoA $[-3.53,+3.79]$~bpm, $r=0.9933$), comparable to the watch application's exported HR ($n=592$: bias $-0.33$~bpm, SD 1.30~bpm, $r=0.9968$). Across all 601 windows, however, 30~s SDNN (bias $+12.04$~ms, LoA $[-69.26,+93.34]$~ms, $r=0.440$) and RMSSD (bias $+17.50$~ms, LoA $[-106.88,+141.89]$~ms, $r=0.296$) showed large apparent bias. Stratification by beat accuracy exposed an abrupt threshold (Fig.~\ref{fig:morph}(c)). On the 411 windows (68.4\%) with exact detection ($F_1=1.000$), HR bias was $+0.003$~bpm (MAE 0.009~bpm), SDNN MAE was 0.298~ms, and RMSSD MAE was 0.715~ms (bias $+0.057$~ms, SD 1.265~ms). On the remaining 190 windows ($F_1<1.0$), HR error stayed small (MAE 1.60~bpm), yet SDNN MAE rose to 52.0~ms and RMSSD MAE surged to 81.3~ms (bias $+55.2$~ms).

The independent Hilbert-envelope detector reproduced the same threshold: median $F_1=1.000$ (mean 0.986), median timing MAE 0.93~ms, RMSSD MAE 0.705~ms on exact windows ($n=419$, bias $+0.041$~ms), and RMSSD MAE 66.0~ms on imperfect windows ($n=182$, bias $+60.7$~ms). In Subject P14, whose Lead~I QRS amplitude was low (0.17~mV) amid isolated watch transients, switching to Hilbert detection raised median $F_1$ from 0.588 to 0.974, confirming that low-amplitude detector sensitivity rather than timing drift explained the difference.

\subsection{Quantitative Audit of Unmodified Wearable-Application Labels}
Inconclusive watch-application outputs fell into two distinct signal-quality groups (Fig.~\ref{fig:quality}(c)). The nine aligned poor-signal recordings (plus ten alignment failures) exhibited severe waveform corruption (median $r=0.253$, SNR $-13.09$~dB, $F_1=0.727$). Conversely, one severely corrupted pre-exercise recording from Subject P30 ($\mathrm{std}=1.043$~mV, $r=0.173$, SNR $-17.69$~dB, $F_1=0.941$) received the normal-sinus label, showing that proprietary application outputs cannot serve as a sole signal-quality screen.

In contrast, inconclusive-other outputs ($n=26$) showed clean waveform fidelity ($r=0.862$, SNR $+4.82$~dB, $F_1=1.000$) paired with high reference RR-interval variability (median SDNN 91.8~ms, RMSSD 78.4~ms versus cohort subject median RMSSD 35.5~ms). All three unmodified atrial fibrillation outputs occurred pre-exercise in one 19-year-old participant (Subject P28; Fig.~\ref{fig:waveforms}(c)). All three windows achieved exact beat agreement ($F_1=1.000$) under both QRS detectors, high waveform correlation ($r=0.961, 0.864, 0.954$; median SNR $+8.68$~dB), intact P-wave template correlation ($0.929, 0.899, 0.946$), resting heart rate 86.2, 86.2, and 90.5~bpm, and elevated cyclical RR-interval variability (overall RR range 539--953~ms; SDNN 110.0, 105.1, and 97.7~ms; RMSSD 89.1, 82.0, and 74.5~ms; only 2--3 successive RR differences exceeding 150~ms per 43--45-beat window). Because the dataset contains no clinician-adjudicated rhythm diagnoses, no diagnostic label is assigned to these recordings; objectively, the watch flagged three high-quality traces exhibiting pronounced beat-to-beat RR variability in a participant below the typical $\ge22$-year intended-use age.

\subsection{Waveform Adaptation and Clinical Fidelity Audit}
\begin{figure}[!htbp]
\centering
\includegraphics[width=0.96\textwidth,height=0.30\textheight,keepaspectratio]{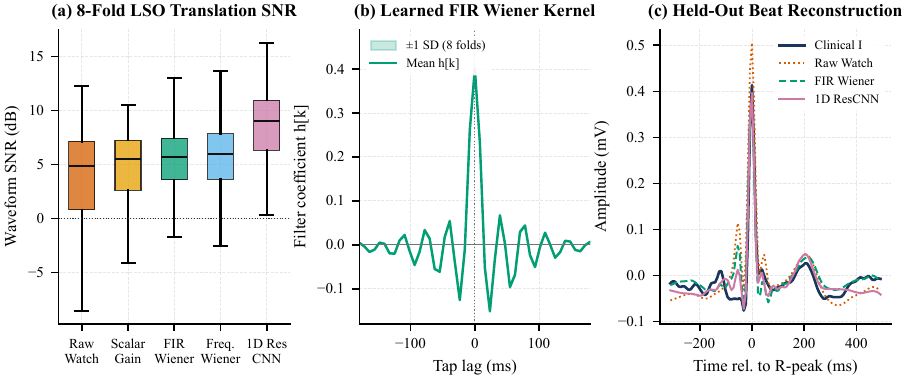}
\caption{Eight-fold leave-four-subjects-out Lead~I adaptation benchmark ($n=601$ aligned windows). (a)~Per-window waveform SNR distributions (outliers omitted for readability). (b)~Mean learned 65-tap symmetric FIR Wiener kernel across eight folds ($\pm$1~SD), showing zero-phase band-equalization ringing. (c)~Held-out beat reconstruction from Subject P07 post-exercise (raw $r=0.868$, $+3.28$~dB; FIR $r=0.916$, $+7.90$~dB; ResCNN $r=0.950$, $+9.91$~dB), attenuating spurious pre-QRS overshoot and peak gain bias.}
\label{fig:mapping}
\end{figure}

Table~\ref{tab:mapping} and Fig.~\ref{fig:mapping} present 8-fold leave-four-subjects-out Lead~I adaptation results. Unweighted OLS gain collapsed to a mean slope of 0.385 (range 0.364--0.432) because two extreme 1.04--1.05~mV watch bursts dominated squared residuals, lowering median SNR from $+4.84$ to $+3.50$~dB. Unsupervised inverse-variance weighting restored the slope to 0.662 and improved SNR to $+5.52$~dB ($p=1.78\times10^{-4}$ vs.\ raw). Both robust Wiener filters raised SNR modestly ($+1.84$~dB mean for FIR, $p=8.75\times10^{-6}$; $+2.04$~dB mean for frequency-domain, $p=1.11\times10^{-6}$) and tightened the lower correlation quartile (0.706 to 0.781), yet more than doubled log-spectral distance (9.05 to 19.55--20.40~dB) by over-attenuating low-coherence bands.

\begin{table}[!htbp]
\centering
\caption{Leave-Four-Subjects-Out Lead~I Adaptation Across 601 Aligned Windows}
\label{tab:mapping}
\footnotesize
\setlength{\tabcolsep}{4pt}
\resizebox{\ifdim\width>\textwidth\textwidth\else\width\fi}{!}{%
\begin{tabular}{lccccc}
\toprule
Method & Med.\ $r$ [IQR] & NRMSE & SNR (dB) & LSD (dB) & Pre / Post SNR (dB) \\
\midrule
Raw watch (0.5--40~Hz) & 0.868 [0.71, 0.92] & 0.573 & +4.84 & 9.05 & +4.97 / +4.62 \\
Scalar gain (naive OLS) & 0.868 [0.71, 0.92] & 0.669 & +3.50 & 14.75 & +3.73 / +3.20 \\
Scalar gain (robust IVW) & 0.868 [0.71, 0.92] & 0.530 & +5.52 & 11.08 & +5.97 / +4.97 \\
65-tap FIR Wiener & 0.868 [0.78, 0.91] & 0.520 & +5.68 & 20.40 & +5.90 / +5.51 \\
Freq.-domain Wiener & 0.882 [0.78, 0.92] & 0.503 & +5.97 & 19.55 & +6.55 / +5.68 \\
ResCNN (single model, 6.5k) & 0.943 [0.89, 0.96] & 0.354 & +9.03 & 2.68 & +9.82 / +7.92 \\
ResCNN (3-init mean$\pm$SD) & 0.942$\pm$0.001 & 0.354$\pm$0.006 & +9.02$\pm$0.15 & 2.72$\pm$0.10 & n.a. \\
ResCNN (3-init ens.) & 0.944 [0.89, 0.96] & 0.349 & +9.13 & 2.68 & n.a. \\
\bottomrule
\end{tabular}%
}
\end{table}

Across three independent per-fold random initializations, the 6,481-parameter ResCNN achieved median $r=0.942\pm0.001$, NRMSE $0.354\pm0.006$, SNR $+9.02\pm0.15$~dB, and LSD $2.72\pm0.10$~dB, requiring 2.58~ms per 30~s window on a standard CPU. In the primary 8-fold evaluation, ResCNN outperformed raw wearable input and both Wiener filters in all 32 of 32 held-out participants ($p=4.66\times10^{-10}$, the two-sided Wilcoxon floor for $N=32$), yielding mean gains of $\Delta r=+0.122$ and $\Delta\mathrm{SNR}=+5.30$~dB over raw wearable input and $\Delta r=+0.088$ and $\Delta\mathrm{SNR}=+3.27$~dB over frequency-domain Wiener while reducing LSD by 70\% (9.05 to 2.68~dB).

\begin{table}[!htbp]
\centering
\caption{Clinical Morphology and Timing Audit Before and After Adaptation on 0.5--40~Hz Bandpassed Signals ($n=601$ Held-Out Windows)}
\label{tab:clinical}
\footnotesize
\setlength{\tabcolsep}{5pt}
\resizebox{\ifdim\width>\textwidth\textwidth\else\width\fi}{!}{%
\begin{tabular}{lcccc}
\toprule
Metric & Raw Watch & FIR Wiener & ResCNN (Single) & 3-Init Ens. \\
\midrule
ST bias, med.\ ($\mu$V) & $-40.1$ & $-26.6$ & $-1.0$ & $-1.1$ \\
$\lvert\mathrm{ST\ diff.}\rvert$, med.\ ($\mu$V) & 40.1 & 26.6 & 16.5 & 16.1 \\
Negative ST windows (\%) & 98.7 & 89.2 & 52.4 & 52.2 \\
Full-beat template $r$ & 0.966 & 0.948 & 0.984 & 0.986 \\
QRS template $r$ & 0.984 & 0.989 & 0.994 & 0.995 \\
T-wave template $r$ & 0.969 & 0.986 & 0.992 & 0.992 \\
P-wave template $r$ & 0.900 & 0.883 & 0.855 & 0.867 \\
R-amp.\ ratio (pred/ref) & 1.076 & 0.873 & 0.987 & 0.981 \\
R-peak $F_1$, mean & 0.974 & 0.975 & 0.978 & 0.979 \\
R-peak MAE, med.\ (ms) & 0.93 & 1.18 & 0.78 & 0.80 \\
$\lvert\mathrm{RMSSD\ err.}\rvert$, med.\ (ms) & 0.81 & 0.86 & 0.74 & 0.72 \\
$\lvert\mathrm{RMSSD\ err.}\rvert$, mean (ms) & 26.1 & 25.6 & 35.7 & 34.5 \\
\bottomrule
\end{tabular}%
}
\end{table}

Table~\ref{tab:clinical} evaluates downstream electrocardiological fidelity. The ResCNN eliminated systematic ST-segment bias (median $-40.1$ to $-1.0~\mu$V for the single initialization and $-1.1~\mu$V for the ensemble; negative fraction 98.7\% to 52.2--52.4\%, ensemble IQR $[-14.4,+17.3]~\mu$V), calibrated R-wave amplitude (1.076 to 0.987, whereas FIR under-scaled to 0.873), and strengthened full-beat (0.966 to 0.986), QRS (0.984 to 0.995), and T-wave (0.969 to 0.992) template correlations. Mean R-peak $F_1$ rose slightly (0.974 to 0.979), median timing MAE decreased (0.93 to 0.78~ms), and median absolute RMSSD error improved (0.81 to 0.72~ms). Two trade-offs merit note. First, low-amplitude P-wave correlation declined slightly (0.900 to 0.855--0.867), reflecting mild smoothing of low-SNR pre-QRS energy. Second, while 17 of 189 imperfect raw windows recovered exact $F_1=1.000$ (subset mean $F_1$ rose 0.918 to 0.934), a few boundary errors under fixed-threshold detection lowered the exact-match count (412 raw to 384 single-initialization and 398 ensemble), raising mean RMSSD MAE from 26.1 to 34.5--35.7~ms.

\subsection{Cross-Lead Coupling Across the 12-Lead System}
\begin{figure}[!htbp]
\centering
\includegraphics[width=0.96\textwidth,height=0.30\textheight,keepaspectratio]{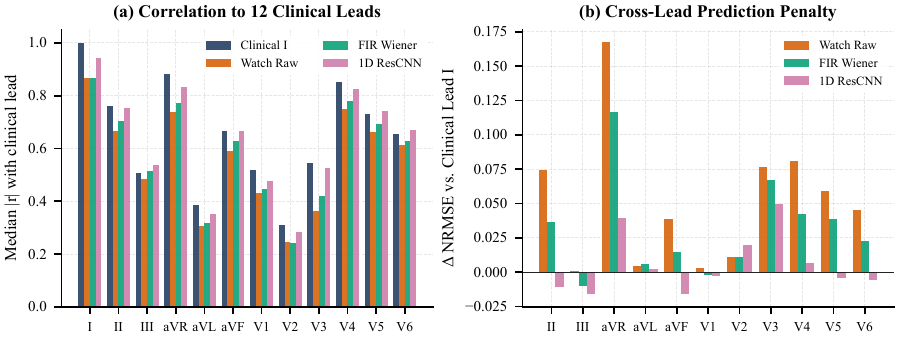}
\caption{Cross-lead coupling across all 12 clinical leads under 8-fold leave-four-subjects-out validation. (a)~Median absolute correlation $|r|$ between each clinical lead and clinical Lead~I, raw watch, FIR Wiener, and ResCNN outputs. (b)~Single-slope projection penalty ($\Delta$NRMSE relative to clinical Lead~I) for the 11 remaining leads.}
\label{fig:crosslead}
\end{figure}

Substituting raw smartwatch Lead~I reduced median absolute correlation with the strongest Lead~I-coupled clinical leads (Fig.~\ref{fig:crosslead}): aVR (0.884 to 0.740, $+0.167$ NRMSE penalty), V3 (0.544 to 0.364, $+0.077$), V4 (0.851 to 0.750, $+0.081$), and II (0.761 to 0.667, $+0.074$). FIR Wiener filtering recovered one-third to one-half of this degradation. ResCNN adaptation restored correlation close to clinical Lead~I across nearly every lead (II 0.752, aVR 0.832, V3 0.525, V4 0.826, V5 0.743, and V6 0.671). On Leads~II, III, aVF, V1, V5, and V6, ResCNN single-slope $\Delta$NRMSE fell slightly below zero ($-0.003$ to $-0.016$) because modest denoising removed uncorrelated clinical Lead~I noise that inflates single-slope projection variance. Leads nearly orthogonal to Lead~I (aVL, V2) remained weakly predictable even from clinical Lead~I ($\mathrm{NRMSE}\approx 1.0$).

\section{Discussion}
For clinicians and investigators interpreting consumer smartwatch ECGs, three practical conclusions emerge. First, the primary discrepancy between Garmin Venu~3 Lead~I and clinical Lead~I is not the 128~Hz sampling rate (only 0.001\% of clinical energy lies above 64~Hz), but an effective passband near 1.2--25~Hz combined with uncorrelated sub-2~Hz baseline drift and rare high-amplitude transients. Clinicians should exercise caution before interpreting mild ST-segment depression on raw dry-electrode smartwatch strips as clinically meaningful, echoing classical findings on low-frequency response~\cite{berson1966low}, design-related ST artifacts~\cite{tayler1985artefactual}, and 0.5~Hz monitoring filter errors~\cite{buendia2012highbandpass}. Similarly, investigators transferring models trained on clinical 12-lead archives such as PTB-XL~\cite{wagner2020ptbxl} or multi-lead deep networks~\cite{ribeiro2020automatic} should incorporate bandpass augmentation near 1.2--25~Hz rather than relying solely on downsampling to 128~Hz, addressing the clinical-to-smartwatch mismatch~\cite{jang2025mismatch} and broader translation gap~\cite{elmedany2026wrist}.

Second, unmodified watch-application outputs mix signal-quality checks, fixed heart-rate cutoffs, and RR-irregularity heuristics rather than providing clinical diagnoses. Higher post-exercise resting heart rate moved 66 clean traces into rate-limited inconclusive bins, one severely corrupted 1.043~mV recording received the normal-sinus label, and all three atrial fibrillation labels occurred in one 19-year-old participant whose simultaneous reference Lead~I showed intact P-wave correlation and cyclical RR-interval variability (539--953~ms). Although this dataset lacks clinician-adjudicated rhythm labels, these patterns parallel prior evaluations reporting limitations beyond simple rhythm screening~\cite{strik2021smartwatch}, reduced specificity with coexisting anomalies~\cite{racine2022coexisting}, inconclusive rates across wearable devices~\cite{mannhart2023basel}, and the benefit of identifying regularity within irregular RR sequences~\cite{velraeds2023improving}. Objective signal-quality gating and age-appropriate clinical review remain essential before acting on consumer outputs, consistent with professional digital-device guidance~\cite{svennberg2022digital} and pediatric smartwatch observations~\cite{leroux2022pediatric}.

Third, beat-timing accuracy on reliably aligned smartwatch ECGs is already sub-millisecond relative to clinical Lead~I, so ultra-short HRV reliability is governed almost entirely by exact beat detection rather than sampling rate. Waveform adaptation via a compact 6,481-parameter ResCNN outperforms linear Wiener filtering across every participant, removes median ST-segment bias, enhances QRS and T-wave morphology, and restores cross-lead coupling with 2.58~ms CPU inference per 30~s strip. At the same time, slight P-wave smoothing and persistent mean RMSSD error confirm that waveform adaptation should complement, rather than replace, explicit RR-interval artifact rejection and inspection of unmodified traces when evaluating atrial activity.

Several limitations apply. The analyzed cohort includes 32 healthy young adults (five aged 19--21~years) recorded with one smartwatch model while seated at rest before and after moderate exercise. These findings should not be extrapolated directly to patients with arrhythmias or ischemia, older populations, other wearable manufacturers employing different analog front ends, or active ambulatory motion during exercise. The clinical reference used Mason--Likar torso electrodes rather than standard distal limb placement, which can shift Lead~I QRS polarity and amplitude, and watch-application labels were computed under a single fixed account profile with no clinician-adjudicated rhythm diagnoses. Finally, 30~s HRV indices reflect paired beat-level agreement rather than clinical autonomic risk stratification.

\section{Conclusions}
In simultaneous recordings from 32 healthy adults, differences between Garmin Venu~3 and clinical Lead~I ECGs are governed by an effective 1.2--25~Hz near-zero-phase passband, uncorrelated sub-2~Hz drift, and occasional high-amplitude transients rather than 128~Hz sampling. High-pass filtering explains 74\% of the systematic $-40.1~\mu$V ST-segment bias, and two independent QRS detectors confirm an abrupt beat-error threshold governing 30~s HRV agreement. Under strict leave-four-subjects-out validation, a compact 6,481-parameter 1D residual CNN runs in 2.58~ms per 30~s window, outperforms robust linear Wiener filtering across all 32 subjects, removes median ST-segment bias, improves QRS and T-wave fidelity, and restores cross-lead coupling to the clinical 12-lead ECG, while highlighting minor P-wave smoothing and the ongoing need for RR artifact filtering.

\section*{Ethics Approval and Consent}
This study is a secondary analysis of a publicly available, de-identified PhysioNet dataset released under a CC~BY~4.0 license; no new human subjects were recruited, and institutional ethics approval and informed consent were obtained by the original data collectors~\cite{puszkarski2026smartwatch}.

\section*{Data Availability}
All ECG waveforms and metadata analyzed in this study are publicly available on PhysioNet (\url{https://doi.org/10.13026/b402-y671})~\cite{puszkarski2026smartwatch}.

\section*{Funding}
This research did not receive any specific grant from funding agencies in the public, commercial, or not-for-profit sectors.

\section*{Declaration of Competing Interest}
The authors declare no competing financial interests or personal relationships that could have appeared to influence the work reported in this paper.

\section*{CRediT Authorship Contribution Statement}
Sagnik De: Conceptualization, Methodology, Software, Formal analysis, Visualization, Writing -- original draft, Writing -- review and editing. Anil Kumar Gupta: Supervision, Validation, Writing -- review and editing.

\bibliographystyle{elsarticle-num}
\bibliography{references}

\end{document}